\documentclass[a4paper,fleqn]{cas-dc}

\usepackage[numbers,sort&compress]{natbib}

\usepackage[caption=false]{subfig}
\usepackage{hyperref}
\usepackage{tikz}
\usetikzlibrary{arrows.meta,positioning,shapes.geometric}

\newcommand{\ALG}{\textsf{\upshape ALG}\xspace}
\newcommand{\OPT}{\textsf{\upshape OPT}\xspace}

\newcommand{\COSTALGtwo}{cost_{\ALG}(G, 2)}
\newcommand{\COSTALGk}{cost_{\ALG}(G, k)}

\newcommand{\COSTOPTone}{cost_{\OPT}(G, 1)}
\newcommand{\COSTOPTtwo}{cost_{\OPT}(G, 2)}
\newcommand{\COSTOPTk}{cost_{\OPT}(G, k)}
\DeclareRobustCommand{\set}[1]{\{#1\}}
\newtheorem{theorem}{Theorem}

\newproof{proof}{Proof}
\newenvironment{paperfigure}[1]{%
	\begin{figure}[pos=#1]
}{%
	\end{figure}
}

\begin{document}
\let\WriteBookmarks\relax
\renewcommand{\floatpagefraction}{1}
\renewcommand{\textfraction}{.001}

\shorttitle{Online Exploration of Unicyclic Graphs}

% \shortauthors{Y Higashikawa et~al.}
\shortauthors{Higashikawa and Okayama}

\title [mode = title]{Online Exploration of Unicyclic Graphs with Two Searchers under Metric Edge Weights}




\author[1]{Yuya Higashikawa}[
	orcid=0009-0009-8371-0350
]

% \cormark[1]


% \ead{}


\credit{
	Methodology,
	Supervision,
	Validation,
	Writing -- review and editing%
}

\affiliation[1]{organization={Graduate School of Information Science, University of Hyogo},
	addressline={Kobe Campus for Commerce, 8-2-1 Gakuen Nishimachi, Nishi-ku},
	city={Kobe},
	% citysep={}, % Uncomment if no comma needed between city and postcode
	postcode={651-2197},
	state={Hyogo},
	country={Japan}
}

\author[1]{Daiki Okayama}[
	orcid=0009-0006-1657-9717
]

\cormark[1]

% Footnote of the second author

% Email id of the second author
\ead{okymd4aiki@gmail.com}

\ead[url]{https://okayama.daiki.dev}

\credit{
	Conceptualization,
	Formal analysis,
	Methodology,
	Visualization,
	Writing -- original draft,
	Writing -- review and editing%
}

\cortext[1]{Corresponding author}



\begin{abstract}
	We study the problem of online graph exploration with two searchers, in which every vertex must be visited by at least one searcher, and all searchers start and end at the same vertex called the origin.
	The graph is initially unknown to the searchers.
	A searcher can traverse an edge in time equal to its weight, and when a searcher first visits a vertex, all of its neighbors and the weights of the incident edges are revealed.
	The objective is to minimize the time until every vertex has been visited by at least one searcher and all searchers have returned to the origin.

	For tadpole graphs with arbitrary positive edge weights, van den Akker et al. (2024) established a lower bound of \(3 / 2\) and an upper bound of \(5 / 2\) with complete communication.
	We improve the lower bound from \(3 / 2\) to \(2\), even for unit-weight tadpole graphs and even when searchers can reverse direction within edges.
	We also give a \(2\)-competitive algorithm for unicyclic graphs with metric edge weights, even under write-read communication.
	Since unit-weight tadpole graphs are a subclass of unicyclic graphs with metric edge weights, the optimal deterministic competitive ratio is \(2\).
\end{abstract}


% Keywords
% Each keyword is separated by \sep

\maketitle
\hypersetup{
	pdftitle={Online Exploration of Unicyclic Graphs with Two Searchers under Metric Edge Weights},
	pdfauthor={Yuya Higashikawa, Daiki Okayama},
	pdfkeywords={Online algorithms, Graph exploration, Competitive ratio}
}

% Main text
\section{Introduction}

We study online graph exploration by multiple searchers, motivated by search-and-rescue applications in disaster environments.

The \textit{online graph exploration problem}, more precisely the \textit{online vertex exploration problem}, is defined as follows.
Let \(G = (V, E)\) be an unknown connected finite simple graph, and let \(k\) searchers initially be located at a designated origin \(s \in V\).
Each vertex has a unique identifier, and each edge \(e \in E\) has a positive weight \(|e|\).

Initially, the searchers know only the neighborhood of \(s\): the identifiers of its adjacent vertices and the weights of its incident edges.
Whenever a searcher visits a vertex \(v\), it learns the weights of all edges incident to \(v\) and the identifiers of their other endpoints.
Thus, the graph is revealed online as the searchers explore it.
We assume that all searchers move along edges at unit speed.
Traversing an edge \(e\) requires time \(|e|\).
Following \citet{higashikawa2014online}, we distinguish between two movement models.
In the \textit{returnable model}, a searcher may stop or reverse direction at any point along an edge, whereas in the \textit{non-returnable model}, it may do so only at a vertex.
Following \citet{fraigniaud2006collective}, we also distinguish between two communication models: complete and write-read.
The \textit{complete communication model} (also called the \textit{global communication model}) makes information obtained by any searcher immediately available to all searchers, whereas the \textit{write-read communication model} allows searchers to leave messages at visited vertices and read messages stored there.

The objective is to minimize the time until every vertex has been visited by at least one searcher and all searchers have returned to \(s\).
We assume that each searcher has unlimited memory and computational power.
Throughout this paper, we consider deterministic online algorithms.

Let \(\mathcal{G}\) be a family of graphs, and assume that the searchers know that the unknown graph belongs to \(\mathcal{G}\).
For an online algorithm \ALG that explores a graph \(G \in \mathcal{G}\) with \(k\) searchers, let \(\COSTALGk\) denote the time until every vertex has been visited and all searchers have returned to \(s\).
Also, let \OPT be an optimal exploration algorithm that knows \(G\) in advance and uses \(k\) searchers, and let \(\COSTOPTk\) be defined similarly.
The competitive ratio of \ALG on \(\mathcal{G}\) is
\[
	\sup_{G \in \mathcal{G}} \frac{\COSTALGk}{\COSTOPTk}.
\]
We say that \ALG is \(c\)-competitive if its competitive ratio is at most \(c\).
\paragraph{Related Work.}
\citet{kalyanasundaram1994constructing} initiated the study of online graph exploration with one searcher.
For general weighted graphs, the best known upper bound on the competitive ratio remained \(\mathcal{O}(\log n)\) for decades, where \(n\) is the number of vertices~\citep{rosenkrantz1977analysis,megow2012online}.
\citet{baligacs2026sublogarithmic} and \citet{klimm2026sublogarithmic} independently improved this bound to \(\mathcal{O}(\log n / \log \log n)\).
Shortly thereafter, \citet{baligacs2026constant} gave a deterministic constant-competitive algorithm, resolving a longstanding open question posed by \citet{kalyanasundaram1994constructing}.
On the other hand, \citet{baligacs2026lower} improved the lower bound from \(10 / 3\)~\citep{birx2021improved} to \(4\), even for subcubic planar graphs.
The problem has also been extensively studied on restricted graph classes, including cycles~\citep{miyazaki2009online}, tadpole graphs~\citep{brandt2020online}, unicyclic graphs~\citep{kobayashi2024improved,fritsch2026optimal}, and cactus graphs~\citep{fritsch2021online}.

The problem becomes more difficult when multiple searchers are available.
In general, no deterministic online algorithm can achieve a competitive ratio independent of the number of searchers, even on trees with complete communication~\citep{dynia2007robots,disser2020general}.
However, \citet{dereniowski2015fast} gave an exploration algorithm for unit-weight graphs and showed that it is \(\mathcal{O}(1)\)-competitive when sufficiently many searchers are available relative to the graph size.

For cycles with two searchers, \citet{higashikawa2014online} established the optimal competitive ratio \(3 / 2\) in the non-returnable model with complete communication.
The problem has also been studied on trees~\citep{higashikawa2014online,fraigniaud2006collective,cosson2024breaking,cosson2024collective,cosson2026polylogarithmic} and grid graphs~\citep{ortolf2012online,higashikawa2026online} under various communication models.
Note that the optimal competitive ratio for unit-weight trees with two searchers is \(3 / 2\) with write-read communication~\citep{fraigniaud2006collective,brass2011multirobot}.
If searchers can also communicate when they meet on an edge, the same competitive ratio is achievable for weighted trees in the returnable model~\citep{higashikawa2014online}.

The work most closely related to ours is that of \citet{van2024multi}, who studied tadpole graphs in the non-returnable model with complete communication.
They established upper bounds of \(5 / 2\), \(2\), and \(3 / 2\) on the competitive ratio for two, three, and four or more searchers, respectively, and a lower bound of \(3 / 2\) for two or more searchers.

In this paper, we focus on the exploration of tadpole and unicyclic graphs by two searchers.
A \textit{tadpole graph} consists of a cycle and a path that share exactly one vertex, which is an endpoint of the path; we call them the \textit{cycle} and the \textit{tail}, respectively.
A \textit{unicyclic graph} is a connected graph containing exactly one cycle.
We say that a weighted graph has \textit{metric edge weights} if every edge is a shortest path between its endpoints.
For a unicyclic graph, this is equivalent to each cycle edge having weight at most half the total weight of the cycle.

\paragraph{Our Results.}
We first give a \(2\)-competitive algorithm for unicyclic graphs with metric edge weights in the non-returnable model with write-read communication.
Whereas van den Akker et al.'s upper bound allows arbitrary positive edge weights, ours assumes metric edge weights and uses more restricted communication.

We then improve the lower bound on the competitive ratio for exploring tadpole graphs with two searchers from \(3 / 2\) to \(2\), even on unit-weight tadpole graphs.
Both lower bounds hold under complete communication, but ours remains valid even in the returnable model.

Together, these results show that the optimal competitive ratio for exploring unicyclic graphs with metric edge weights using two searchers is \(2\).

\section{An exploration algorithm for unicyclic graphs with metric edge weights}\label{sec:algorithm}

In this section, we give an exploration algorithm for unicyclic graphs in the non-returnable model with write-read communication.

Given a unicyclic graph \(G = (V, E)\) with origin \(s\), let \(C\) be the edge set of its unique cycle and \(P\) the edge set of the unique path from \(s\) to the cycle.
Let \(s'\) be the endpoint of this path on the cycle (possibly \(s' = s\), although we will assume \(s \ne s'\) later).
For an edge set \(F \subseteq E\), write \(|F| \coloneq \sum_{e \in F} |e|\).
Let \(V(P)\) and \(V(C)\) denote the vertex sets of the path and the cycle, respectively.
The graph \((V, E \setminus (P \cup C))\) is a forest, each component of which contains exactly one vertex of \(V(P) \cup V(C)\).
We root each component at its unique vertex \(r \in V(P) \cup V(C)\).
For each child \(v\) of \(r\), the subtree induced by \(r\), \(v\), and all descendants of \(v\) is called a \emph{pendant tree} rooted at \(r\); see Figure~\ref{fig:unicyclic-structure}.

\begin{paperfigure}{ht}
	\centering
	\resizebox{\columnwidth}{!}{%
		% Generated from figures/pendant-tree-decomposition.drawio page 1 via drawio SVG.
% The intermediate SVG was sanitized by drawio2tikz.
\def \globalscale {1.000000}
\begin{tikzpicture}[y=1pt, x=1pt, yscale=\globalscale, xscale=\globalscale, every node/.append style={scale=\globalscale}, inner sep=0pt, outer sep=0pt]
  \path[draw=gray,line width=0.75pt,miter limit=10,dash pattern=on 0.75pt off 1.5pt] (77.025, 47.895) .. controls (74.495, 45.665) and (72.06, 45.047) .. (69.72, 46.043) .. controls (67.38, 47.042) and (62.75, 50.593) .. (55.83, 56.693) .. controls (48.905, 62.793) and (43.743, 68.203) .. (40.343, 72.922) .. controls (36.943, 77.643) and (31.63, 81.145) .. (24.405, 83.43) .. controls (17.18, 85.72) and (14.807, 90.847) .. (17.288, 98.812) .. controls (19.763, 106.778) and (24.98, 114.665) .. (32.94, 122.475) .. controls (40.895, 130.28) and (49.302, 131.098) .. (58.162, 124.927) .. controls (67.017, 118.757) and (72.393, 110.87) .. (74.287, 101.265) .. controls (76.183, 91.665) and (75.388, 85.3) .. (71.903, 82.17) .. controls (68.418, 79.04) and (66.515, 74.805) .. (66.195, 69.465) .. controls (65.875, 64.125) and (68.185, 60.662) .. (73.125, 59.078) .. controls (78.06, 57.488) and (79.465, 53.987) .. (77.34, 48.578);

  \path[draw=gray,line width=0.75pt,miter limit=10,dash pattern=on 0.75pt off 1.5pt] (125.933, 41.812) .. controls (122.808, 39.713) and (119.79, 39.905) .. (116.88, 42.39) .. controls (113.97, 44.87) and (113.433, 47.847) .. (115.267, 51.323) .. controls (117.108, 54.797) and (120.463, 56.837) .. (125.333, 57.443) .. controls (130.202, 58.047) and (139.94, 63.998) .. (154.545, 75.293) .. controls (169.155, 86.587) and (183.208, 84.935) .. (196.702, 70.335) .. controls (210.202, 55.735) and (208.66, 44.277) .. (192.075, 35.963) .. controls (175.485, 27.643) and (162.55, 28.748) .. (153.27, 39.278) .. controls (143.99, 49.808) and (135.018, 50.745) .. (126.352, 42.09);

  \path[draw=black,line width=2.25pt,draw opacity=0,miter limit=4] (1.125, 109.125) -- (226.125, 109.125) -- (226.125, 11.625) -- (1.125, 11.625) -- cycle;

  \path[draw=black,line width=0.75pt,miter limit=10] (145.222, 55.26) .. controls (145.222, 55.26) and (149.15, 52.658) .. (157.005, 47.453);

  \path[draw=black,line width=0.75pt,miter limit=10] (145.32, 59.332) .. controls (145.32, 59.332) and (152.188, 63.528) .. (165.922, 71.918);

  \path[draw=black,line width=0.75pt,miter limit=4,fill=white] (145.875, 57.375) .. controls (145.875, 55.304) and (144.196, 53.625) .. (142.125, 53.625) .. controls (140.054, 53.625) and (138.375, 55.304) .. (138.375, 57.375) .. controls (138.375, 59.446) and (140.054, 61.125) .. (142.125, 61.125) .. controls (144.196, 61.125) and (145.875, 59.446) .. (145.875, 57.375) -- cycle;

  \path[draw=black,line width=0.75pt,miter limit=10] (162.78, 42.72) .. controls (162.78, 42.72) and (163.51, 41.99) .. (164.97, 40.53);

  \path[draw=black,line width=0.75pt,miter limit=4,fill=white] (163.875, 45.375) .. controls (163.875, 43.304) and (162.196, 41.625) .. (160.125, 41.625) .. controls (158.054, 41.625) and (156.375, 43.304) .. (156.375, 45.375) .. controls (156.375, 47.446) and (158.054, 49.125) .. (160.125, 49.125) .. controls (162.196, 49.125) and (163.875, 47.446) .. (163.875, 45.375) -- cycle;

  \path[draw=black,line width=0.75pt,miter limit=10] (126.075, 49.852) .. controls (126.075, 49.852) and (130.29, 51.835) .. (138.72, 55.8);

  \path[draw=black,line width=0.75pt,miter limit=10] (123.285, 44.685) .. controls (123.285, 44.685) and (124.343, 38.895) .. (126.458, 27.315);

  \path[draw=black,line width=0.75pt,miter limit=10] (122.625, 52.125) .. controls (122.625, 52.125) and (122.817, 55.127) .. (123.203, 61.133);

  \path[draw=black,line width=0.75pt,miter limit=4,fill=white] (126.375, 48.375) .. controls (126.375, 46.304) and (124.696, 44.625) .. (122.625, 44.625) .. controls (120.554, 44.625) and (118.875, 46.304) .. (118.875, 48.375) .. controls (118.875, 50.446) and (120.554, 52.125) .. (122.625, 52.125) .. controls (124.696, 52.125) and (126.375, 50.446) .. (126.375, 48.375) -- cycle;

  \path[draw=black,line width=0.75pt,miter limit=4,fill=white] (172.875, 73.875) .. controls (172.875, 71.804) and (171.196, 70.125) .. (169.125, 70.125) .. controls (167.054, 70.125) and (165.375, 71.804) .. (165.375, 73.875) .. controls (165.375, 75.946) and (167.054, 77.625) .. (169.125, 77.625) .. controls (171.196, 77.625) and (172.875, 75.946) .. (172.875, 73.875) -- cycle;

  \path[draw=black,line width=0.75pt,miter limit=10] (74.602, 52.477) .. controls (74.602, 52.477) and (80.37, 51.76) .. (91.905, 50.325);

  \path[draw=black,line width=0.75pt,miter limit=10] (95.407, 46.133) .. controls (95.407, 46.133) and (94.822, 38.627) .. (93.653, 23.618);

  \path[draw=black,line width=0.75pt,miter limit=10] (99.375, 49.755) .. controls (99.375, 49.755) and (105.877, 49.365) .. (118.882, 48.585);

  \path[draw=black,line width=0.75pt,miter limit=10] (92.79, 52.328) .. controls (92.79, 52.328) and (88.17, 56.432) .. (78.93, 64.642);

  \path[draw=black,line width=0.75pt,miter limit=4,fill=white] (99.375, 49.875) .. controls (99.375, 47.804) and (97.696, 46.125) .. (95.625, 46.125) .. controls (93.554, 46.125) and (91.875, 47.804) .. (91.875, 49.875) .. controls (91.875, 51.946) and (93.554, 53.625) .. (95.625, 53.625) .. controls (97.696, 53.625) and (99.375, 51.946) .. (99.375, 49.875) -- cycle;

  \path[draw=black,line width=0.75pt,miter limit=10] (123.39, 23.25) .. controls (123.39, 23.25) and (114.627, 22.263) .. (97.102, 20.288);

  \path[draw=black,line width=0.75pt,miter limit=10] (130.605, 22.23) .. controls (130.605, 22.23) and (134.535, 20.66) .. (142.395, 17.52);

  \path[draw=black,line width=0.75pt,miter limit=4,fill=white] (130.875, 23.625) .. controls (130.875, 21.554) and (129.196, 19.875) .. (127.125, 19.875) .. controls (125.054, 19.875) and (123.375, 21.554) .. (123.375, 23.625) .. controls (123.375, 25.696) and (125.054, 27.375) .. (127.125, 27.375) .. controls (129.196, 27.375) and (130.875, 25.696) .. (130.875, 23.625) -- cycle;

  \path[draw=black,line width=0.75pt,miter limit=4,fill=white] (97.125, 19.875) .. controls (97.125, 17.804) and (95.446, 16.125) .. (93.375, 16.125) .. controls (91.304, 16.125) and (89.625, 17.804) .. (89.625, 19.875) .. controls (89.625, 21.946) and (91.304, 23.625) .. (93.375, 23.625) .. controls (95.446, 23.625) and (97.125, 21.946) .. (97.125, 19.875) -- cycle;

  \path[draw=black,line width=0.75pt,miter limit=10] (186.03, 7.53) .. controls (186.03, 7.53) and (189.32, 10.76) .. (195.9, 17.22);

  \path[draw=black,line width=0.75pt,miter limit=4,fill=white] (187.125, 4.875) .. controls (187.125, 2.804) and (185.446, 1.125) .. (183.375, 1.125) .. controls (181.304, 1.125) and (179.625, 2.804) .. (179.625, 4.875) .. controls (179.625, 6.946) and (181.304, 8.625) .. (183.375, 8.625) .. controls (185.446, 8.625) and (187.125, 6.946) .. (187.125, 4.875) -- cycle;

  \path[draw=black,line width=0.75pt,miter limit=10] (156.352, 8.212) .. controls (156.352, 8.212) and (164.12, 7.252) .. (179.655, 5.333);

  \path[draw=black,line width=0.75pt,miter limit=10] (148.275, 13.245) .. controls (148.275, 13.245) and (148.89, 12.635) .. (150.12, 11.415);

  \path[draw=black,line width=0.75pt,miter limit=4,fill=white] (149.625, 16.125) .. controls (149.625, 14.054) and (147.946, 12.375) .. (145.875, 12.375) .. controls (143.804, 12.375) and (142.125, 14.054) .. (142.125, 16.125) .. controls (142.125, 18.196) and (143.804, 19.875) .. (145.875, 19.875) .. controls (147.946, 19.875) and (149.625, 18.196) .. (149.625, 16.125) -- cycle;

  \path[draw=black,line width=0.75pt,miter limit=4,fill=white] (156.375, 8.625) .. controls (156.375, 6.554) and (154.696, 4.875) .. (152.625, 4.875) .. controls (150.554, 4.875) and (148.875, 6.554) .. (148.875, 8.625) .. controls (148.875, 10.696) and (150.554, 12.375) .. (152.625, 12.375) .. controls (154.696, 12.375) and (156.375, 10.696) .. (156.375, 8.625) -- cycle;

  \path[draw=black,line width=0.75pt,miter limit=10] (171.015, 39.48) .. controls (171.015, 39.48) and (179.073, 43.397) .. (195.188, 51.233);

  \path[draw=black,line width=0.75pt,miter limit=4,fill=white] (171.375, 37.875) .. controls (171.375, 35.804) and (169.696, 34.125) .. (167.625, 34.125) .. controls (165.554, 34.125) and (163.875, 35.804) .. (163.875, 37.875) .. controls (163.875, 39.946) and (165.554, 41.625) .. (167.625, 41.625) .. controls (169.696, 41.625) and (171.375, 39.946) .. (171.375, 37.875) -- cycle;

  \path[draw=black,line width=0.75pt,miter limit=4,fill=white] (202.305, 52.875) .. controls (202.305, 50.804) and (200.626, 49.125) .. (198.555, 49.125) .. controls (196.484, 49.125) and (194.805, 50.804) .. (194.805, 52.875) .. controls (194.805, 54.946) and (196.484, 56.625) .. (198.555, 56.625) .. controls (200.626, 56.625) and (202.305, 54.946) .. (202.305, 52.875) -- cycle;

  \path[draw=black,line width=0.75pt,miter limit=4,fill=white] (202.305, 19.875) .. controls (202.305, 17.804) and (200.626, 16.125) .. (198.555, 16.125) .. controls (196.484, 16.125) and (194.805, 17.804) .. (194.805, 19.875) .. controls (194.805, 21.946) and (196.484, 23.625) .. (198.555, 23.625) .. controls (200.626, 23.625) and (202.305, 21.946) .. (202.305, 19.875) -- cycle;

  \path[draw=black,line width=0.75pt,miter limit=10] (68.797, 49.755) .. controls (68.797, 49.755) and (66.92, 46.843) .. (63.165, 41.017);

  \path[draw=black,line width=0.75pt,miter limit=10] (68.047, 55.335) .. controls (68.047, 55.335) and (63.175, 59.685) .. (53.43, 68.385);

  \path[draw=black,line width=0.75pt,miter limit=4,fill=white] (74.625, 52.875) .. controls (74.625, 50.804) and (72.946, 49.125) .. (70.875, 49.125) .. controls (68.804, 49.125) and (67.125, 50.804) .. (67.125, 52.875) .. controls (67.125, 54.946) and (68.804, 56.625) .. (70.875, 56.625) .. controls (72.946, 56.625) and (74.625, 54.946) .. (74.625, 52.875) -- cycle;

  \path[draw=black,line width=0.75pt,miter limit=4,fill=black] (64.875, 37.875) .. controls (64.875, 35.804) and (63.196, 34.125) .. (61.125, 34.125) .. controls (59.054, 34.125) and (57.375, 35.804) .. (57.375, 37.875) .. controls (57.375, 39.946) and (59.054, 41.625) .. (61.125, 41.625) .. controls (63.196, 41.625) and (64.875, 39.946) .. (64.875, 37.875) -- cycle;

  \path[draw=black,line width=0.75pt,miter limit=10] (79.095, 69.42) .. controls (79.095, 69.42) and (83.632, 73.12) .. (92.707, 80.52);

  \path[draw=black,line width=0.75pt,miter limit=4,fill=white] (79.875, 67.125) .. controls (79.875, 65.054) and (78.196, 63.375) .. (76.125, 63.375) .. controls (74.054, 63.375) and (72.375, 65.054) .. (72.375, 67.125) .. controls (72.375, 69.196) and (74.054, 70.875) .. (76.125, 70.875) .. controls (78.196, 70.875) and (79.875, 69.196) .. (79.875, 67.125) -- cycle;

  \path[draw=black,line width=0.75pt,miter limit=10] (48.375, 73.875) .. controls (48.375, 73.875) and (46.125, 76.875) .. (41.625, 82.875);

  \path[draw=black,line width=0.75pt,miter limit=10] (53.025, 73.755) .. controls (53.025, 73.755) and (54.903, 75.855) .. (58.657, 80.055);

  \path[draw=black,line width=0.75pt,miter limit=4,fill=white] (54.375, 70.875) .. controls (54.375, 68.804) and (52.696, 67.125) .. (50.625, 67.125) .. controls (48.554, 67.125) and (46.875, 68.804) .. (46.875, 70.875) .. controls (46.875, 72.946) and (48.554, 74.625) .. (50.625, 74.625) .. controls (52.696, 74.625) and (54.375, 72.946) .. (54.375, 70.875) -- cycle;

  \path[draw=black,line width=0.75pt,miter limit=10] (35.895, 87.27) .. controls (35.895, 87.27) and (34.465, 87.84) .. (31.605, 88.98);

  \path[draw=black,line width=0.75pt,miter limit=4,fill=white] (43.125, 85.875) .. controls (43.125, 83.804) and (41.446, 82.125) .. (39.375, 82.125) .. controls (37.304, 82.125) and (35.625, 83.804) .. (35.625, 85.875) .. controls (35.625, 87.946) and (37.304, 89.625) .. (39.375, 89.625) .. controls (41.446, 89.625) and (43.125, 87.946) .. (43.125, 85.875) -- cycle;

  \path[draw=black,line width=0.75pt,miter limit=4,fill=white] (31.875, 90.375) .. controls (31.875, 88.304) and (30.196, 86.625) .. (28.125, 86.625) .. controls (26.054, 86.625) and (24.375, 88.304) .. (24.375, 90.375) .. controls (24.375, 92.446) and (26.054, 94.125) .. (28.125, 94.125) .. controls (30.196, 94.125) and (31.875, 92.446) .. (31.875, 90.375) -- cycle;

  \path[draw=black,line width=0.75pt,miter limit=10] (62.948, 86.153) .. controls (62.948, 86.153) and (63.72, 87.475) .. (65.265, 90.12);

  \path[draw=black,line width=0.75pt,miter limit=4,fill=white] (64.875, 82.875) .. controls (64.875, 80.804) and (63.196, 79.125) .. (61.125, 79.125) .. controls (59.054, 79.125) and (57.375, 80.804) .. (57.375, 82.875) .. controls (57.375, 84.946) and (59.054, 86.625) .. (61.125, 86.625) .. controls (63.196, 86.625) and (64.875, 84.946) .. (64.875, 82.875) -- cycle;

  \path[draw=black,line width=0.75pt,miter limit=10] (65.648, 96.825) .. controls (65.648, 96.825) and (63.665, 101.04) .. (59.7, 109.47);

  \path[draw=black,line width=0.75pt,miter limit=4,fill=white] (70.875, 93.375) .. controls (70.875, 91.304) and (69.196, 89.625) .. (67.125, 89.625) .. controls (65.054, 89.625) and (63.375, 91.304) .. (63.375, 93.375) .. controls (63.375, 95.446) and (65.054, 97.125) .. (67.125, 97.125) .. controls (69.196, 97.125) and (70.875, 95.446) .. (70.875, 93.375) -- cycle;

  \path[draw=black,line width=0.75pt,miter limit=10] (54.727, 114.458) .. controls (54.727, 114.458) and (51.977, 115.87) .. (46.477, 118.695);

  \path[draw=black,line width=0.75pt,miter limit=4,fill=white] (61.875, 112.875) .. controls (61.875, 110.804) and (60.196, 109.125) .. (58.125, 109.125) .. controls (56.054, 109.125) and (54.375, 110.804) .. (54.375, 112.875) .. controls (54.375, 114.946) and (56.054, 116.625) .. (58.125, 116.625) .. controls (60.196, 116.625) and (61.875, 114.946) .. (61.875, 112.875) -- cycle;

  \path[draw=black,line width=0.75pt,miter limit=4,fill=white] (46.875, 120.375) .. controls (46.875, 118.304) and (45.196, 116.625) .. (43.125, 116.625) .. controls (41.054, 116.625) and (39.375, 118.304) .. (39.375, 120.375) .. controls (39.375, 122.446) and (41.054, 124.125) .. (43.125, 124.125) .. controls (45.196, 124.125) and (46.875, 122.446) .. (46.875, 120.375) -- cycle;

  \path[draw=black,line width=0.75pt,miter limit=10] (98.812, 84.847) .. controls (98.812, 84.847) and (103.185, 87.535) .. (111.93, 92.91);

  \path[draw=black,line width=0.75pt,miter limit=4,fill=white] (99.375, 82.875) .. controls (99.375, 80.804) and (97.696, 79.125) .. (95.625, 79.125) .. controls (93.554, 79.125) and (91.875, 80.804) .. (91.875, 82.875) .. controls (91.875, 84.946) and (93.554, 86.625) .. (95.625, 86.625) .. controls (97.696, 86.625) and (99.375, 84.946) .. (99.375, 82.875) -- cycle;

  \path[draw=black,line width=0.75pt,miter limit=10] (118.875, 94.875) .. controls (118.875, 94.875) and (125.375, 94.875) .. (138.375, 94.875);

  \path[draw=black,line width=0.75pt,miter limit=4,fill=white] (118.875, 94.875) .. controls (118.875, 92.804) and (117.196, 91.125) .. (115.125, 91.125) .. controls (113.054, 91.125) and (111.375, 92.804) .. (111.375, 94.875) .. controls (111.375, 96.946) and (113.054, 98.625) .. (115.125, 98.625) .. controls (117.196, 98.625) and (118.875, 96.946) .. (118.875, 94.875) -- cycle;

  \path[draw=black,line width=0.75pt,miter limit=4,fill=white] (145.875, 94.875) .. controls (145.875, 92.804) and (144.196, 91.125) .. (142.125, 91.125) .. controls (140.054, 91.125) and (138.375, 92.804) .. (138.375, 94.875) .. controls (138.375, 96.946) and (140.054, 98.625) .. (142.125, 98.625) .. controls (144.196, 98.625) and (145.875, 96.946) .. (145.875, 94.875) -- cycle;

  \path[draw=black,line width=0.75pt,miter limit=10] (116.708, 113.273) .. controls (116.708, 113.273) and (118.12, 116.022) .. (120.945, 121.523);

  \path[draw=black,line width=0.75pt,miter limit=4,fill=white] (118.875, 109.875) .. controls (118.875, 107.804) and (117.196, 106.125) .. (115.125, 106.125) .. controls (113.054, 106.125) and (111.375, 107.804) .. (111.375, 109.875) .. controls (111.375, 111.946) and (113.054, 113.625) .. (115.125, 113.625) .. controls (117.196, 113.625) and (118.875, 111.946) .. (118.875, 109.875) -- cycle;

  \path[draw=black,line width=0.75pt,miter limit=4,fill=white] (126.375, 124.875) .. controls (126.375, 122.804) and (124.696, 121.125) .. (122.625, 121.125) .. controls (120.554, 121.125) and (118.875, 122.804) .. (118.875, 124.875) .. controls (118.875, 126.946) and (120.554, 128.625) .. (122.625, 128.625) .. controls (124.696, 128.625) and (126.375, 126.946) .. (126.375, 124.875) -- cycle;

  \path[draw=black,line width=0.75pt,miter limit=10] (115.125, 98.625) .. controls (115.125, 98.625) and (115.125, 101.125) .. (115.125, 106.125);

  \node[anchor=center] (drawio2tikzcenter0line0) at (52.125, 36){\fontsize{8.2pt}{9.9pt}\selectfont \(s\)};

  \path[draw=black,line width=0.75pt,miter limit=4,fill=white] (127.125, 64.875) .. controls (127.125, 62.804) and (125.446, 61.125) .. (123.375, 61.125) .. controls (121.304, 61.125) and (119.625, 62.804) .. (119.625, 64.875) .. controls (119.625, 66.946) and (121.304, 68.625) .. (123.375, 68.625) .. controls (125.446, 68.625) and (127.125, 66.946) .. (127.125, 64.875) -- cycle;

  \node[anchor=center] (drawio2tikzcenter1line0) at (87.375, 43.5){\fontsize{8.2pt}{9.9pt}\selectfont \(s'\)};

  \path[draw=black,line width=7.5pt,draw opacity=0.3,line cap=round,line join=round] (60.48, 37.838) -- (70.365, 52.898) -- (95.137, 50.198) -- (122.055, 48.66) -- (126.54, 23.842) -- (93.195, 20.062) -- (94.905, 47.858);
\end{tikzpicture}
	}
	\caption{
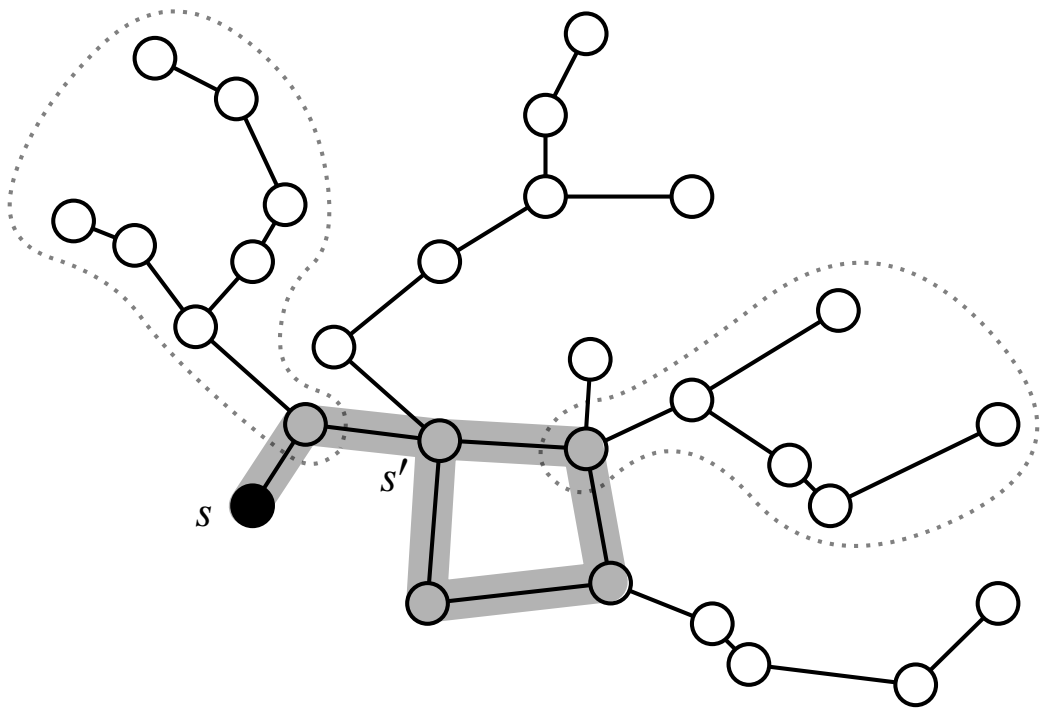
		A unicyclic graph with origin \(s\) and the endpoint \(s'\) of the path \(P\) on the cycle \(C\).
		The path \(P\) and cycle \(C\) are shaded, and the dotted regions highlight some pendant trees.
	}
	\label{fig:unicyclic-structure}
\end{paperfigure}

We aim to achieve a competitive ratio \(2\) by completing the exploration with two searchers within the optimal exploration time for one searcher.
Indeed, \(\COSTOPTone \le 2\COSTOPTtwo\), since concatenating the two closed walks of an optimal exploration with two searchers yields an exploration with one searcher of cost at most \(2\COSTOPTtwo\).
In particular, it follows from \citet[Lemma~3.6]{fritsch2021online} (or can easily be seen directly) that for every unicyclic graph with metric edge weights, there exists an optimal exploration with one searcher that traverses every cycle edge once and every non-cycle edge twice.
Thus, \(\COSTOPTone = |C| + 2|E \setminus C|\).

To meet this time bound, we design the algorithm so that each searcher basically follows
\[
	s \xrightarrow{P} s' \xrightarrow{C} s' \xrightarrow{P} s,
\]
exploring some pendant trees along the way.

More specifically, both searchers follow the same edge-selection rule.
Whenever a searcher visits a vertex \(u\), it immediately traverses an incident edge according to the following priority order:
\begin{enumerate}
	\item an edge the searcher has not traversed, preferring one not recorded at \(u\) by the other searcher; and
	\item the edge the searcher traversed least recently (if all incident edges have been traversed by the searcher).
\end{enumerate}
Ties are broken by choosing the edge whose other endpoint has the smallest identifier.

A searcher stops when it returns to the origin \(s\) and has already traversed every incident edge.
To simplify the stopping rule, we conceptually attach a new vertex to the original origin by a virtual edge of zero traversal time.
Both searchers start at the new vertex and traverse the virtual edge at time \(0\).
We henceforth use \(s\) to denote the new origin, extending \(G\) and \(P\) accordingly.
When a searcher returns to \(s\) after time \(0\), it stops.

To implement the above rules using only write-read communication, each searcher remembers its own traversal order.
Before traversing an edge \(e = \set{u, v}\) from \(u\) to \(v\), a searcher records \(e\) at \(u\); upon reaching \(v\), it records \(e\) at \(v\) as well.
If both searchers need to select an edge at the same vertex at the same time, they do so in a fixed order.
The first searcher records its selected edge, and then the second searcher selects an edge.

We now show that, under this algorithm, both searchers return to \(s\), every vertex is visited by at least one searcher, and the algorithm is \(2\)-competitive.

\begin{theorem}\label{thm:upper-bound}
	In the non-returnable model with write-read communication, our algorithm is \(2\)-competitive for unicyclic graphs with metric edge weights.
\end{theorem}

\begin{proof}

	\begin{figure*}[!t]
		\centering
		\resizebox{\textwidth}{!}{%
			\input{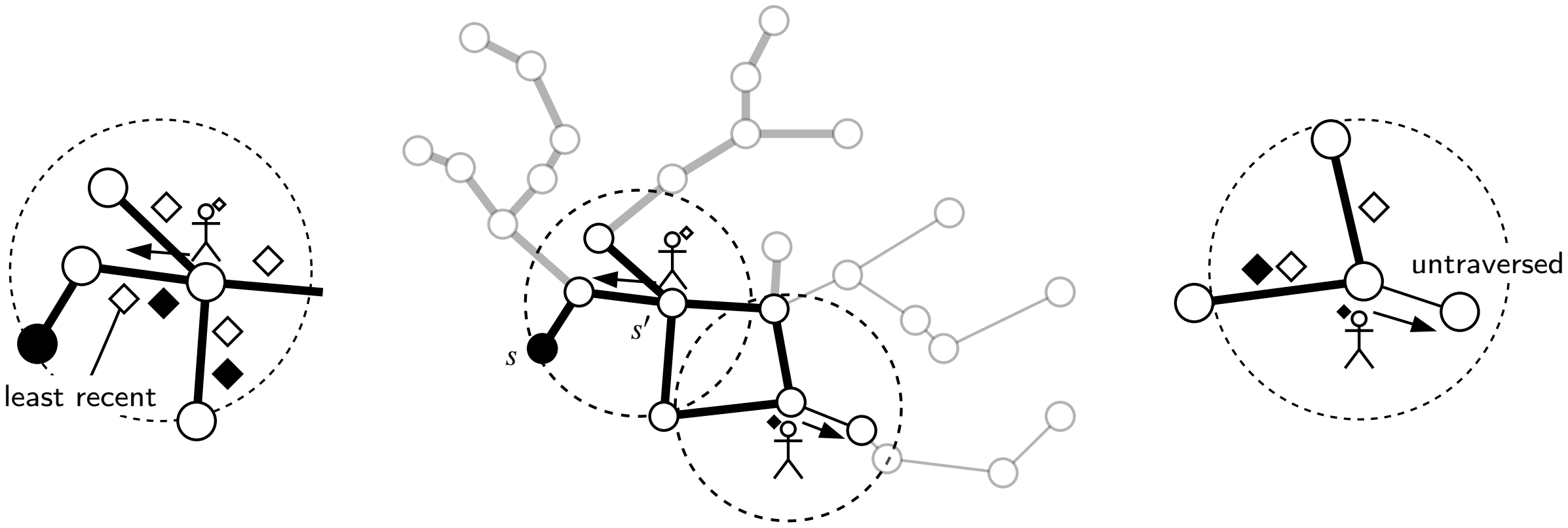}%
		}
		\caption{
			Representative edge selections at vertices on the cycle: returning toward \(s\) at \(s'\) (left) and entering an unexplored pendant tree (right).
			Thick edges have been traversed by at least one searcher.
			The side panels enlarge the dashed regions in the center; hollow and solid diamonds indicate edges recorded by the depicted searcher and the other searcher, respectively.
			Note that this distinction is not required by the algorithm and is shown only for clarity.
		}
		\label{fig:local-record-selections}
	\end{figure*}

	Fix an arbitrary searcher and trace its walk from \(s\) until it returns.
	Starting from \(s\), the searcher follows \(P\) to \(s'\), possibly exploring some pendant trees along the way.
	Whenever the searcher enters a pendant tree, it explores the tree by depth-first search, traversing each edge once in each direction.
	Once the searcher visits \(s'\), it traverses the cycle, possibly exploring some pendant trees along \(C\).
	The searcher then follows \(P\) back to \(s\), exploring every pendant tree it has not yet explored along the way.
	Indeed, at each vertex \(u \in V(P) \setminus \{s\}\), Rule~1 makes the searcher explore every pendant tree rooted at \(u\) that it has not yet explored, regardless of the other searcher's progress.
	Once the searcher has traversed all edges incident to \(u\), Rule~2 selects the edge of \(P\) toward \(s\), which is the least recently traversed incident edge.
	Consequently, each searcher traverses every cycle edge at most once and every non-cycle edge at most twice (once in each direction).

	To show that every vertex is visited, it remains to check that every pendant tree is explored.
	As each searcher returns from \(s'\) to \(s\) along \(P\), it explores every pendant tree rooted at a vertex in \(V(P)\) that it has not yet explored.
	For a vertex \(u \in V(C) \setminus \{s'\}\), let \(A\) be the searcher that leaves \(u\) last, and let \(B\) be the other searcher.
	By then, both cycle edges incident to \(u\) have been recorded by \(B\).
	Hence, if some pendant-tree edge at \(u\) has been traversed by neither searcher, \(A\) selects it before the cycle edge that \(A\) has not yet traversed.
	Every pendant tree is therefore explored; see Figure~\ref{fig:local-record-selections} for the edge selections at cycle vertices.

	Since every vertex is visited and both searchers return to \(s\) by time \(|C| + 2|E \setminus C|\), we have
	\[
		\begin{aligned}
			\COSTALGtwo & \le |C| + 2|E \setminus C| \\
			            & = \COSTOPTone              \\
			            & \le 2\COSTOPTtwo,
		\end{aligned}
	\]
	which completes the proof.
	\qed
\end{proof}

\section{An improved lower bound for tadpole graphs}\label{sec:lower-bound}

In this section, we prove a lower bound for the exploration of unit-weight tadpole graphs with two searchers in the returnable model with complete communication.
The adversary constructs the input graph online based only on the positions of the searchers.

\begin{theorem}\label{thm:lower-bound}
	For any \(\delta > 0\), there is no deterministic online algorithm for exploring unit-weight tadpole graphs with two searchers that achieves a competitive ratio \(2 - \delta\), even in the returnable model with complete communication.
\end{theorem}

\begin{proof}
	Fix an arbitrary deterministic algorithm \(\ALG\).
	The adversary chooses a positive even integer \(L\) such that \(8 / (L + 4) < \delta\).

	The adversary grows three internally disjoint paths from \(s\), keeping the searchers from determining which two will form the cycle and which will become the tail.
	Initially, the adversary places the two searchers at \(s\) and reveals three unit-weight edges incident to \(s\), each leading to an unvisited vertex.
	Whenever a searcher visits an unvisited endpoint, the adversary adds one unit-weight edge from that vertex to a new unvisited vertex.
	Thus, each path always ends at an unvisited vertex.

	At each time \(t\), label these paths \(P_1(t)\), \(P_2(t)\), and \(P_3(t)\) so that their lengths are nonincreasing.
	For \(i \in \set{1, 2, 3}\), let \(u_i(t)\) be the unvisited endpoint of \(P_i(t)\), let \(f_i(t)\) be its visited neighbor, and let \(\ell_i(t)\) be the distance from \(s\) to \(f_i(t)\).
	Thus,
	\[
		\ell_1(t) \ge \ell_2(t) \ge \ell_3(t).
	\]
	Each path \(P_i(t)\) has length \(\ell_i(t) + 1\); see Figure~\ref{fig:lower-bound-01}.
	The labels may change over time as the path lengths change.
	We say that a searcher is at the frontier of \(P_i(t)\) if it is located at \(f_i(t)\) or in the interior of the edge \(\set{f_i(t), u_i(t)}\).
	Subject to the ordering by length, we label a path with a searcher at its frontier as \(P_2(t)\) whenever possible.
	Any remaining ties are broken according to a fixed ordering of the three edges incident to \(s\).

	\begin{paperfigure}{ht}
		\centering
		\resizebox{1.0\linewidth}{!}{%
			% Generated from lower-bound-constructions.drawio page 1 via drawio SVG.
% The intermediate SVG was sanitized by drawio2tikz.
\def \globalscale {1.000000}
\begin{tikzpicture}[y=1pt, x=1pt, yscale=\globalscale, xscale=\globalscale, every node/.append style={scale=\globalscale}, inner sep=0pt, outer sep=0pt]
  \path[draw=black,line width=0.75pt,draw opacity=0,miter limit=4] (0.375, 98.625) -- (225.375, 98.625) -- (225.375, 1.125) -- (0.375, 1.125) -- cycle;

  \path[draw=black,line width=0.75pt,miter limit=10] (92.625, 77.625) .. controls (92.625, 77.625) and (95.125, 77.625) .. (100.125, 77.625);

  \path[draw=black,line width=0.75pt,miter limit=10] (88.875, 67.875) .. controls (88.875, 67.875) and (88.875, 69.875) .. (88.875, 73.875);

  \path[draw=black,line width=0.75pt,miter limit=10] (85.125, 77.625) .. controls (85.125, 77.625) and (82.625, 77.625) .. (77.625, 77.625);

  \path[draw=black,line width=0.75pt,miter limit=4,fill=black] (92.625, 77.625) .. controls (92.625, 75.554) and (90.946, 73.875) .. (88.875, 73.875) .. controls (86.804, 73.875) and (85.125, 75.554) .. (85.125, 77.625) .. controls (85.125, 79.696) and (86.804, 81.375) .. (88.875, 81.375) .. controls (90.946, 81.375) and (92.625, 79.696) .. (92.625, 77.625) -- cycle;

  \path[draw=black,line width=0.75pt,miter limit=10] (107.625, 77.625) .. controls (107.625, 77.625) and (109.875, 77.625) .. (114.375, 77.625);

  \path[draw=black,line width=0.75pt,miter limit=4,fill=white] (107.625, 77.625) .. controls (107.625, 75.554) and (105.946, 73.875) .. (103.875, 73.875) .. controls (101.804, 73.875) and (100.125, 75.554) .. (100.125, 77.625) .. controls (100.125, 79.696) and (101.804, 81.375) .. (103.875, 81.375) .. controls (105.946, 81.375) and (107.625, 79.696) .. (107.625, 77.625) -- cycle;

  \path[draw=black,line width=0.75pt,miter limit=10] (70.125, 77.625) .. controls (70.125, 77.625) and (67.625, 77.625) .. (62.625, 77.625);

  \path[draw=black,line width=0.75pt,miter limit=4,fill=white] (77.625, 77.625) .. controls (77.625, 75.554) and (75.946, 73.875) .. (73.875, 73.875) .. controls (71.804, 73.875) and (70.125, 75.554) .. (70.125, 77.625) .. controls (70.125, 79.696) and (71.804, 81.375) .. (73.875, 81.375) .. controls (75.946, 81.375) and (77.625, 79.696) .. (77.625, 77.625) -- cycle;

  \path[draw=black,line width=0.75pt,miter limit=10,dash pattern=on 2.25pt off 2.25pt] (88.875, 46.125) .. controls (88.875, 46.125) and (88.875, 40.875) .. (88.875, 30.375);

  \path[draw=black,line width=0.75pt,miter limit=4,fill=white] (92.625, 49.875) .. controls (92.625, 47.804) and (90.946, 46.125) .. (88.875, 46.125) .. controls (86.804, 46.125) and (85.125, 47.804) .. (85.125, 49.875) .. controls (85.125, 51.946) and (86.804, 53.625) .. (88.875, 53.625) .. controls (90.946, 53.625) and (92.625, 51.946) .. (92.625, 49.875) -- cycle;

  \path[draw=black,line width=0.75pt,miter limit=10] (70.125, 26.865) .. controls (70.125, 26.865) and (76.398, 24.75) .. (88.942, 20.52);

  \path[draw=black,line width=0.75pt,miter limit=4,fill=white] (68.25, 33.75) .. controls (68.25, 32.714) and (67.411, 31.875) .. (66.375, 31.875) .. controls (65.339, 31.875) and (64.5, 32.714) .. (64.5, 33.75) .. controls (64.5, 34.786) and (65.339, 35.625) .. (66.375, 35.625) .. controls (67.411, 35.625) and (68.25, 34.786) .. (68.25, 33.75) -- cycle;

  \path[draw=black,line width=0.75pt,miter limit=10] (66.375, 31.875) -- (66.375, 25.628) (66.375, 30.622) -- (62.625, 30.622) (66.375, 30.622) -- (70.125, 30.622) (66.375, 25.628) -- (62.625, 20.625) (66.375, 25.628) -- (70.125, 20.625);

  \path[draw=black,line width=0.75pt,miter limit=4,fill=white] (124.5, 62.25) .. controls (124.5, 61.214) and (123.661, 60.375) .. (122.625, 60.375) .. controls (121.589, 60.375) and (120.75, 61.214) .. (120.75, 62.25) .. controls (120.75, 63.286) and (121.589, 64.125) .. (122.625, 64.125) .. controls (123.661, 64.125) and (124.5, 63.286) .. (124.5, 62.25) -- cycle;

  \path[draw=black,line width=0.75pt,miter limit=10] (122.625, 60.375) -- (122.625, 54.127) (122.625, 59.123) -- (118.875, 59.123) (122.625, 59.123) -- (126.375, 59.123) (122.625, 54.127) -- (118.875, 49.125) (122.625, 54.127) -- (126.375, 49.125);

  \path[draw=black,line width=0.75pt,miter limit=4,fill=white] (62.625, 77.625) .. controls (62.625, 75.554) and (60.946, 73.875) .. (58.875, 73.875) .. controls (56.804, 73.875) and (55.125, 75.554) .. (55.125, 77.625) .. controls (55.125, 79.696) and (56.804, 81.375) .. (58.875, 81.375) .. controls (60.946, 81.375) and (62.625, 79.696) .. (62.625, 77.625) -- cycle;

  \path[draw=black,line width=0.75pt,miter limit=10,dash pattern=on 2.25pt off 2.25pt] (55.125, 77.625) .. controls (55.125, 77.625) and (52.625, 77.625) .. (47.625, 77.625);

  \path[draw=black,line width=0.75pt,miter limit=4,fill=white] (92.625, 26.625) .. controls (92.625, 24.554) and (90.946, 22.875) .. (88.875, 22.875) .. controls (86.804, 22.875) and (85.125, 24.554) .. (85.125, 26.625) .. controls (85.125, 28.696) and (86.804, 30.375) .. (88.875, 30.375) .. controls (90.946, 30.375) and (92.625, 28.696) .. (92.625, 26.625) -- cycle;

  \path[draw=black,line width=0.75pt,miter limit=10,dash pattern=on 2.25pt off 2.25pt] (121.875, 77.625) .. controls (121.875, 77.625) and (136.125, 77.625) .. (164.625, 77.625);

  \path[draw=black,line width=0.75pt,miter limit=10] (172.125, 77.625) .. controls (172.125, 77.625) and (174.625, 77.625) .. (179.625, 77.625);

  \path[draw=black,line width=0.75pt,miter limit=4,fill=white] (172.125, 77.625) .. controls (172.125, 75.554) and (170.446, 73.875) .. (168.375, 73.875) .. controls (166.304, 73.875) and (164.625, 75.554) .. (164.625, 77.625) .. controls (164.625, 79.696) and (166.304, 81.375) .. (168.375, 81.375) .. controls (170.446, 81.375) and (172.125, 79.696) .. (172.125, 77.625) -- cycle;

  \path[draw=black,line width=0.75pt,miter limit=4,fill=white] (47.625, 77.625) .. controls (47.625, 75.554) and (45.946, 73.875) .. (43.875, 73.875) .. controls (41.804, 73.875) and (40.125, 75.554) .. (40.125, 77.625) .. controls (40.125, 79.696) and (41.804, 81.375) .. (43.875, 81.375) .. controls (45.946, 81.375) and (47.625, 79.696) .. (47.625, 77.625) -- cycle;

  \path[draw=black,line width=0.75pt,miter limit=10] (32.625, 77.625) .. controls (32.625, 77.625) and (35.125, 77.625) .. (40.125, 77.625);

  \path[draw=black,line width=0.75pt,miter limit=4,dash pattern=on 2.25pt off 2.25pt,fill=white] (32.625, 77.625) .. controls (32.625, 75.554) and (30.946, 73.875) .. (28.875, 73.875) .. controls (26.804, 73.875) and (25.125, 75.554) .. (25.125, 77.625) .. controls (25.125, 79.696) and (26.804, 81.375) .. (28.875, 81.375) .. controls (30.946, 81.375) and (32.625, 79.696) .. (32.625, 77.625) -- cycle;

  \path[draw=black,line width=0.75pt,miter limit=4,dash pattern=on 2.25pt off 2.25pt,fill=white] (187.125, 77.625) .. controls (187.125, 75.554) and (185.446, 73.875) .. (183.375, 73.875) .. controls (181.304, 73.875) and (179.625, 75.554) .. (179.625, 77.625) .. controls (179.625, 79.696) and (181.304, 81.375) .. (183.375, 81.375) .. controls (185.446, 81.375) and (187.125, 79.696) .. (187.125, 77.625) -- cycle;

  \path[draw=black,line width=0.75pt,miter limit=10] (76.448, 88.875) -- (88.125, 88.875);

  \path[draw=black,line width=0.75pt,miter limit=10] (88.125, 85.875) -- (88.125, 91.875);

  \path[draw=black,line width=0.75pt,miter limit=10] (43.875, 88.92) -- (55.448, 88.92);

  \path[draw=black,line width=0.75pt,miter limit=10] (43.875, 91.92) -- (43.875, 85.92);

  \node[anchor=center] (drawio2tikzcenter0line0) at (66, 89.25){\fontsize{9.0pt}{10.8pt}\selectfont \(\ell_3(t)\)};

  \path[draw=black,line width=0.75pt,miter limit=10] (89.625, 88.875) -- (118.725, 88.875);

  \path[draw=black,line width=0.75pt,miter limit=10] (89.625, 91.875) -- (89.625, 85.875);

  \node[anchor=center] (drawio2tikzcenter1line0) at (129.75, 89.25){\fontsize{9.0pt}{10.8pt}\selectfont \(\ell_1(t)\)};

  \path[draw=black,line width=0.75pt,miter limit=10] (195.907, 46.125) -- (195.907, 26.625);

  \path[draw=black,line width=0.75pt,miter limit=10] (192.907, 26.625) -- (198.907, 26.625);

  \path[draw=black,line width=0.75pt,miter limit=10] (195.907, 77.738) -- (195.907, 61.125);

  \path[draw=black,line width=0.75pt,miter limit=10] (198.907, 77.738) -- (192.907, 77.738);

  \node[anchor=center] (drawio2tikzcenter2line0) at (195, 54){\fontsize{9.0pt}{10.8pt}\selectfont \(\ell_2(t)\)};

  \node[anchor=center] (drawio2tikzcenter3line0) at (168, 68.25){\fontsize{9.0pt}{10.8pt}\selectfont \(f_1(t)\)};

  \node[anchor=center] (drawio2tikzcenter4line0) at (103.5, 28.5){\fontsize{9.0pt}{10.8pt}\selectfont \(f_2(t)\)};

  \node[anchor=center] (drawio2tikzcenter5line0) at (43.5, 68.25){\fontsize{9.0pt}{10.8pt}\selectfont \(f_3(t)\)};

  \node[anchor=center] (drawio2tikzcenter6line0) at (183, 89.25){\fontsize{9.0pt}{10.8pt}\selectfont \(u_1(t)\)};

  \node[anchor=center] (drawio2tikzcenter7line0) at (73.5, 14.25){\fontsize{9.0pt}{10.8pt}\selectfont \(u_2(t)\)};

  \node[anchor=center] (drawio2tikzcenter8line0) at (28.5, 89.25){\fontsize{9.0pt}{10.8pt}\selectfont \(u_3(t)\)};

  \path[draw=black,line width=0.75pt,miter limit=10] (88.875, 60.375) .. controls (88.875, 60.375) and (88.875, 58.125) .. (88.875, 53.625);

  \path[draw=black,line width=0.75pt,miter limit=4,fill=white] (92.625, 64.125) .. controls (92.625, 62.054) and (90.946, 60.375) .. (88.875, 60.375) .. controls (86.804, 60.375) and (85.125, 62.054) .. (85.125, 64.125) .. controls (85.125, 66.196) and (86.804, 67.875) .. (88.875, 67.875) .. controls (90.946, 67.875) and (92.625, 66.196) .. (92.625, 64.125) -- cycle;

  \path[draw=black,line width=0.75pt,miter limit=4,fill=white] (121.875, 77.625) .. controls (121.875, 75.554) and (120.196, 73.875) .. (118.125, 73.875) .. controls (116.054, 73.875) and (114.375, 75.554) .. (114.375, 77.625) .. controls (114.375, 79.696) and (116.054, 81.375) .. (118.125, 81.375) .. controls (120.196, 81.375) and (121.875, 79.696) .. (121.875, 77.625) -- cycle;

  \path[draw=black,line width=0.75pt,miter limit=10] (141.375, 88.905) -- (167.625, 88.905);

  \path[draw=black,line width=0.75pt,miter limit=10] (167.625, 85.905) -- (167.625, 91.905);

  \path[draw=black,line width=0.75pt,miter limit=10] (88.875, 22.875) .. controls (88.875, 22.875) and (88.875, 20.625) .. (88.875, 16.125);

  \path[draw=black,line width=0.75pt,miter limit=4,dash pattern=on 2.25pt off 2.25pt,fill=white] (92.625, 12.375) .. controls (92.625, 10.304) and (90.946, 8.625) .. (88.875, 8.625) .. controls (86.804, 8.625) and (85.125, 10.304) .. (85.125, 12.375) .. controls (85.125, 14.446) and (86.804, 16.125) .. (88.875, 16.125) .. controls (90.946, 16.125) and (92.625, 14.446) .. (92.625, 12.375) -- cycle;

  \node[anchor=center] (drawio2tikzcenter9line0) at (94.5, 73.5){\fontsize{9.0pt}{10.8pt}\selectfont \(s\)};

  \path[draw=black,line width=0.75pt,miter limit=4,fill=black] (89.625, 20.625) .. controls (89.625, 20.211) and (89.289, 19.875) .. (88.875, 19.875) .. controls (88.461, 19.875) and (88.125, 20.211) .. (88.125, 20.625) .. controls (88.125, 21.039) and (88.461, 21.375) .. (88.875, 21.375) .. controls (89.289, 21.375) and (89.625, 21.039) .. (89.625, 20.625) -- cycle;

  \path[draw=black,line width=0.75pt,miter limit=10] (126.375, 64.89) .. controls (126.375, 64.89) and (128.648, 69.1) .. (133.192, 77.52);

  \path[draw=black,line width=0.75pt,miter limit=4,fill=black] (133.875, 77.625) .. controls (133.875, 77.211) and (133.539, 76.875) .. (133.125, 76.875) .. controls (132.711, 76.875) and (132.375, 77.211) .. (132.375, 77.625) .. controls (132.375, 78.039) and (132.711, 78.375) .. (133.125, 78.375) .. controls (133.539, 78.375) and (133.875, 78.039) .. (133.875, 77.625) -- cycle;
\end{tikzpicture}
		}
		\caption{
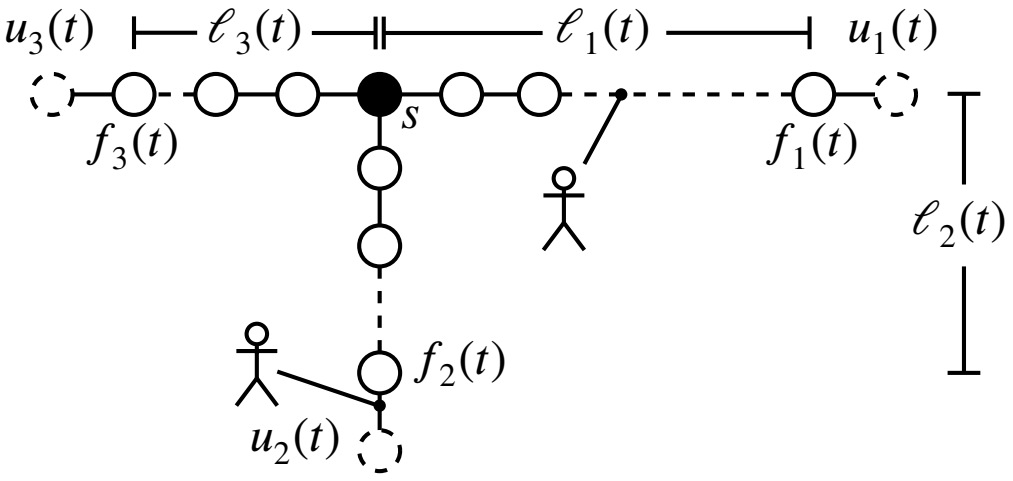
			The three paths constructed by the adversary at time \(t\), ordered by their lengths.
			One searcher is shown at the frontier of \(P_2(t)\).
			Solid vertices are visited, dashed vertices are unvisited, and dashed edges indicate omitted consecutive vertices and edges.
		}
		\label{fig:lower-bound-01}
	\end{paperfigure}

	The adversary keeps extending the paths as described above until time \(L^2\) or the first time at which both of the following conditions hold:
	\begin{itemize}
		\setlength{\topsep}{0.25\baselineskip}
		\setlength{\partopsep}{0pt}
		\setlength{\itemsep}{0pt}
		      \setlength{\parsep}{0pt}
		\item \(\ell_1(t) + \ell_2(t) \ge L\); and
		\item a searcher is at the frontier of \(P_2(t)\).
	\end{itemize}

	We distinguish two cases: the stopping condition is satisfied for the first time at some time \(\tau \le L^2\) (Case~1), or it remains unsatisfied through time \(L^2\) (Case~2).

	\medskip
	\noindent\emph{Case 1.}\enspace
	Suppose that the stopping condition is satisfied at time \(\tau\).
	At time \(\tau\), the adversary creates the cycle by adding a unit-weight edge between \(u_1(\tau)\) and \(u_2(\tau)\), and extends \(P_3(\tau)\) into a tail whose length is approximately half the cycle length.
	We set the tail length to
	\[
		T = \left\lfloor \frac{\ell_1(\tau) + \ell_2(\tau)}{2} \right\rfloor + 1
		\ge \frac{L}{2} + 1,
	\]
	where the inequality follows from the stopping condition.
	By the definition of \(T\),
	\begin{equation}
		2T - 2
		\le \ell_1(\tau) + \ell_2(\tau)
		\le 2T - 1.
		\label{eq:early-tail-length}
	\end{equation}
	Since \(\ell_3(\tau) \le \ell_2(\tau) \le \ell_1(\tau)\), \eqref{eq:early-tail-length} gives \(2\ell_3(\tau) \le 2T - 1\).
	Integrality then gives \(\ell_3(\tau) + 1 \le T\).
	Thus, the adversary can append \(T - \ell_3(\tau) - 1\) unit-weight edges beyond \(u_3(\tau)\), resulting in a tail of length \(T\).
	Let \(G\) denote the resulting tadpole graph; see Figure~\ref{fig:lower-bound-early}.

	\begin{paperfigure}{ht}
		\centering
		\resizebox{1.0\linewidth}{!}{%
			% Generated from figures/lower-bound-constructions.drawio page 2 via drawio SVG.
% The intermediate SVG was sanitized by drawio2tikz.
\def \globalscale {1.000000}
\begin{tikzpicture}[y=1pt, x=1pt, yscale=\globalscale, xscale=\globalscale, every node/.append style={scale=\globalscale}, inner sep=0pt, outer sep=0pt]
  \path[draw=black,line width=0.75pt,draw opacity=0,miter limit=4] (5.625, 97.875) -- (230.625, 97.875) -- (230.625, 0.375) -- (5.625, 0.375) -- cycle;

  \path[draw=black,line width=0.75pt,draw opacity=0,miter limit=4] (0.375, 97.875) -- (225.375, 97.875) -- (225.375, 0.375) -- (0.375, 0.375) -- cycle;

  \path[draw=black,line width=0.75pt,miter limit=10] (106.875, 76.875) .. controls (106.875, 76.875) and (109.375, 76.875) .. (114.375, 76.875);

  \path[draw=black,line width=0.75pt,miter limit=10] (103.125, 67.125) .. controls (103.125, 67.125) and (103.125, 69.125) .. (103.125, 73.125);

  \path[draw=black,line width=0.75pt,miter limit=10] (99.375, 76.875) .. controls (99.375, 76.875) and (96.875, 76.875) .. (91.875, 76.875);

  \path[draw=black,line width=0.75pt,miter limit=4,fill=black] (106.875, 76.875) .. controls (106.875, 74.804) and (105.196, 73.125) .. (103.125, 73.125) .. controls (101.054, 73.125) and (99.375, 74.804) .. (99.375, 76.875) .. controls (99.375, 78.946) and (101.054, 80.625) .. (103.125, 80.625) .. controls (105.196, 80.625) and (106.875, 78.946) .. (106.875, 76.875) -- cycle;

  \path[draw=black,line width=0.75pt,miter limit=10] (121.875, 76.875) .. controls (121.875, 76.875) and (124.125, 76.875) .. (128.625, 76.875);

  \path[draw=black,line width=0.75pt,miter limit=4,fill=white] (121.875, 76.875) .. controls (121.875, 74.804) and (120.196, 73.125) .. (118.125, 73.125) .. controls (116.054, 73.125) and (114.375, 74.804) .. (114.375, 76.875) .. controls (114.375, 78.946) and (116.054, 80.625) .. (118.125, 80.625) .. controls (120.196, 80.625) and (121.875, 78.946) .. (121.875, 76.875) -- cycle;

  \path[draw=black,line width=0.75pt,miter limit=10] (84.375, 76.875) .. controls (84.375, 76.875) and (81.875, 76.875) .. (76.875, 76.875);

  \path[draw=black,line width=0.75pt,miter limit=4,fill=white] (91.875, 76.875) .. controls (91.875, 74.804) and (90.196, 73.125) .. (88.125, 73.125) .. controls (86.054, 73.125) and (84.375, 74.804) .. (84.375, 76.875) .. controls (84.375, 78.946) and (86.054, 80.625) .. (88.125, 80.625) .. controls (90.196, 80.625) and (91.875, 78.946) .. (91.875, 76.875) -- cycle;

  \path[draw=black,line width=0.75pt,miter limit=10,dash pattern=on 2.25pt off 2.25pt] (103.125, 45.375) .. controls (103.125, 45.375) and (103.125, 40.125) .. (103.125, 29.625);

  \path[draw=black,line width=0.75pt,miter limit=4,fill=white] (106.875, 49.125) .. controls (106.875, 47.054) and (105.196, 45.375) .. (103.125, 45.375) .. controls (101.054, 45.375) and (99.375, 47.054) .. (99.375, 49.125) .. controls (99.375, 51.196) and (101.054, 52.875) .. (103.125, 52.875) .. controls (105.196, 52.875) and (106.875, 51.196) .. (106.875, 49.125) -- cycle;

  \path[draw=black,line width=0.75pt,miter limit=10] (84.375, 26.115) .. controls (84.375, 26.115) and (90.648, 24) .. (103.192, 19.77);

  \path[draw=black,line width=0.75pt,miter limit=4,fill=white] (82.5, 33) .. controls (82.5, 31.964) and (81.661, 31.125) .. (80.625, 31.125) .. controls (79.589, 31.125) and (78.75, 31.964) .. (78.75, 33) .. controls (78.75, 34.036) and (79.589, 34.875) .. (80.625, 34.875) .. controls (81.661, 34.875) and (82.5, 34.036) .. (82.5, 33) -- cycle;

  \path[draw=black,line width=0.75pt,miter limit=10] (80.625, 31.125) -- (80.625, 24.878) (80.625, 29.872) -- (76.875, 29.872) (80.625, 29.872) -- (84.375, 29.872) (80.625, 24.878) -- (76.875, 19.875) (80.625, 24.878) -- (84.375, 19.875);

  \path[draw=black,line width=0.75pt,miter limit=4,fill=white] (76.875, 76.875) .. controls (76.875, 74.804) and (75.196, 73.125) .. (73.125, 73.125) .. controls (71.054, 73.125) and (69.375, 74.804) .. (69.375, 76.875) .. controls (69.375, 78.946) and (71.054, 80.625) .. (73.125, 80.625) .. controls (75.196, 80.625) and (76.875, 78.946) .. (76.875, 76.875) -- cycle;

  \path[draw=black,line width=0.75pt,miter limit=10,dash pattern=on 2.25pt off 2.25pt] (69.375, 76.875) .. controls (69.375, 76.875) and (66.875, 76.875) .. (61.875, 76.875);

  \path[draw=black,line width=0.75pt,miter limit=4,fill=white] (106.875, 25.875) .. controls (106.875, 23.804) and (105.196, 22.125) .. (103.125, 22.125) .. controls (101.054, 22.125) and (99.375, 23.804) .. (99.375, 25.875) .. controls (99.375, 27.946) and (101.054, 29.625) .. (103.125, 29.625) .. controls (105.196, 29.625) and (106.875, 27.946) .. (106.875, 25.875) -- cycle;

  \path[draw=black,line width=0.75pt,miter limit=10,dash pattern=on 2.25pt off 2.25pt] (136.125, 76.875) .. controls (136.125, 76.875) and (150.375, 76.875) .. (178.875, 76.875);

  \path[draw=black,line width=0.75pt,miter limit=10] (186.375, 76.875) .. controls (186.375, 76.875) and (188.875, 76.875) .. (193.875, 76.875);

  \path[draw=black,line width=0.75pt,miter limit=4,fill=white] (186.375, 76.875) .. controls (186.375, 74.804) and (184.696, 73.125) .. (182.625, 73.125) .. controls (180.554, 73.125) and (178.875, 74.804) .. (178.875, 76.875) .. controls (178.875, 78.946) and (180.554, 80.625) .. (182.625, 80.625) .. controls (184.696, 80.625) and (186.375, 78.946) .. (186.375, 76.875) -- cycle;

  \path[draw=black,line width=0.75pt,miter limit=4,fill=white] (61.875, 76.875) .. controls (61.875, 74.804) and (60.196, 73.125) .. (58.125, 73.125) .. controls (56.054, 73.125) and (54.375, 74.804) .. (54.375, 76.875) .. controls (54.375, 78.946) and (56.054, 80.625) .. (58.125, 80.625) .. controls (60.196, 80.625) and (61.875, 78.946) .. (61.875, 76.875) -- cycle;

  \path[draw=black,line width=0.75pt,miter limit=10] (46.875, 76.875) .. controls (46.875, 76.875) and (49.375, 76.875) .. (54.375, 76.875);

  \path[draw=black,line width=0.75pt,miter limit=4,dash pattern=on 2.25pt off 2.25pt,fill=white] (46.875, 76.875) .. controls (46.875, 74.804) and (45.196, 73.125) .. (43.125, 73.125) .. controls (41.054, 73.125) and (39.375, 74.804) .. (39.375, 76.875) .. controls (39.375, 78.946) and (41.054, 80.625) .. (43.125, 80.625) .. controls (45.196, 80.625) and (46.875, 78.946) .. (46.875, 76.875) -- cycle;

  \path[draw=black,line width=0.75pt,miter limit=4,dash pattern=on 2.25pt off 2.25pt,fill=white] (201.375, 76.875) .. controls (201.375, 74.804) and (199.696, 73.125) .. (197.625, 73.125) .. controls (195.554, 73.125) and (193.875, 74.804) .. (193.875, 76.875) .. controls (193.875, 78.946) and (195.554, 80.625) .. (197.625, 80.625) .. controls (199.696, 80.625) and (201.375, 78.946) .. (201.375, 76.875) -- cycle;

  \node[anchor=center] (drawio2tikzcenter0line0) at (182.25, 67.5){\fontsize{9.0pt}{10.8pt}\selectfont \(f_1(\tau)\)};

  \node[anchor=center] (drawio2tikzcenter1line0) at (117.75, 27.75){\fontsize{9.0pt}{10.8pt}\selectfont \(f_2(\tau)\)};

  \node[anchor=center] (drawio2tikzcenter2line0) at (57.75, 67.5){\fontsize{9.0pt}{10.8pt}\selectfont \(f_3(\tau)\)};

  \node[anchor=center] (drawio2tikzcenter3line0) at (197.25, 88.5){\fontsize{9.0pt}{10.8pt}\selectfont \(u_1(\tau)\)};

  \node[anchor=center] (drawio2tikzcenter4line0) at (87.75, 13.5){\fontsize{9.0pt}{10.8pt}\selectfont \(u_2(\tau)\)};

  \node[anchor=center] (drawio2tikzcenter5line0) at (42.75, 88.5){\fontsize{9.0pt}{10.8pt}\selectfont \(u_3(\tau)\)};

  \path[draw=black,line width=0.75pt,miter limit=10] (103.125, 59.625) .. controls (103.125, 59.625) and (103.125, 57.375) .. (103.125, 52.875);

  \path[draw=black,line width=0.75pt,miter limit=4,fill=white] (106.875, 63.375) .. controls (106.875, 61.304) and (105.196, 59.625) .. (103.125, 59.625) .. controls (101.054, 59.625) and (99.375, 61.304) .. (99.375, 63.375) .. controls (99.375, 65.446) and (101.054, 67.125) .. (103.125, 67.125) .. controls (105.196, 67.125) and (106.875, 65.446) .. (106.875, 63.375) -- cycle;

  \path[draw=black,line width=0.75pt,miter limit=4,fill=white] (136.125, 76.875) .. controls (136.125, 74.804) and (134.446, 73.125) .. (132.375, 73.125) .. controls (130.304, 73.125) and (128.625, 74.804) .. (128.625, 76.875) .. controls (128.625, 78.946) and (130.304, 80.625) .. (132.375, 80.625) .. controls (134.446, 80.625) and (136.125, 78.946) .. (136.125, 76.875) -- cycle;

  \path[draw=black,line width=0.75pt,miter limit=10] (103.125, 22.125) .. controls (103.125, 22.125) and (103.125, 19.875) .. (103.125, 15.375);

  \path[draw=black,line width=0.75pt,miter limit=4,dash pattern=on 2.25pt off 2.25pt,fill=white] (106.875, 11.625) .. controls (106.875, 9.554) and (105.196, 7.875) .. (103.125, 7.875) .. controls (101.054, 7.875) and (99.375, 9.554) .. (99.375, 11.625) .. controls (99.375, 13.696) and (101.054, 15.375) .. (103.125, 15.375) .. controls (105.196, 15.375) and (106.875, 13.696) .. (106.875, 11.625) -- cycle;

  \node[anchor=center] (drawio2tikzcenter6line0) at (108.75, 72.75){\fontsize{9.0pt}{10.8pt}\selectfont \(s\)};

  \path[draw=black,line width=0.75pt,miter limit=4,fill=black] (103.875, 19.875) .. controls (103.875, 19.461) and (103.539, 19.125) .. (103.125, 19.125) .. controls (102.711, 19.125) and (102.375, 19.461) .. (102.375, 19.875) .. controls (102.375, 20.289) and (102.711, 20.625) .. (103.125, 20.625) .. controls (103.539, 20.625) and (103.875, 20.289) .. (103.875, 19.875) -- cycle;

  \path[draw=black,line width=0.75pt,miter limit=10] (197.625, 73.125) -- (197.625, 19.125) .. controls (197.625, 14.125) and (195.125, 11.625) .. (190.125, 11.625) -- (106.875, 11.625);

  \path[draw=black,line width=0.75pt,miter limit=4,fill=white] (138.75, 61.5) .. controls (138.75, 60.464) and (137.911, 59.625) .. (136.875, 59.625) .. controls (135.839, 59.625) and (135, 60.464) .. (135, 61.5) .. controls (135, 62.536) and (135.839, 63.375) .. (136.875, 63.375) .. controls (137.911, 63.375) and (138.75, 62.536) .. (138.75, 61.5) -- cycle;

  \path[draw=black,line width=0.75pt,miter limit=10] (136.875, 59.625) -- (136.875, 53.377) (136.875, 58.373) -- (133.125, 58.373) (136.875, 58.373) -- (140.625, 58.373) (136.875, 53.377) -- (133.125, 48.375) (136.875, 53.377) -- (140.625, 48.375);

  \path[draw=black,line width=0.75pt,miter limit=10] (140.625, 64.125) .. controls (140.625, 64.125) and (142.898, 68.34) .. (147.442, 76.77);

  \path[draw=black,line width=0.75pt,miter limit=4,fill=black] (148.125, 76.875) .. controls (148.125, 76.461) and (147.789, 76.125) .. (147.375, 76.125) .. controls (146.961, 76.125) and (146.625, 76.461) .. (146.625, 76.875) .. controls (146.625, 77.289) and (146.961, 77.625) .. (147.375, 77.625) .. controls (147.789, 77.625) and (148.125, 77.289) .. (148.125, 76.875) -- cycle;

  \node[anchor=center] (drawio2tikzcenter7line0) at (123.75, 102.75){\fontsize{9.0pt}{10.8pt}\selectfont \(x\)};

  \node[anchor=center] (drawio2tikzcenter8line0) at (57.75, 102){\fontsize{9.0pt}{10.8pt}\selectfont \(T\)};

  \path[draw=black,line width=0.75pt,miter limit=10,dash pattern=on 2.25pt off 2.25pt] (22.223, 76.875) .. controls (22.223, 76.875) and (27.94, 76.875) .. (39.375, 76.875);

  \path[draw=black,line width=0.75pt,miter limit=4,dash pattern=on 2.25pt off 2.25pt,fill=white] (22.223, 76.875) .. controls (22.223, 74.804) and (20.544, 73.125) .. (18.473, 73.125) .. controls (16.401, 73.125) and (14.723, 74.804) .. (14.723, 76.875) .. controls (14.723, 78.946) and (16.401, 80.625) .. (18.473, 80.625) .. controls (20.544, 80.625) and (22.223, 78.946) .. (22.223, 76.875) -- cycle;

  \node[anchor=center] (drawio2tikzcenter9line0) at (72.75, 26.25){\fontsize{9.0pt}{10.8pt}\selectfont \(B\)};

  \node[anchor=center] (drawio2tikzcenter10line0) at (129, 56.25){\fontsize{9.0pt}{10.8pt}\selectfont \(A\)};

  \path[draw=black,line width=0.75pt,miter limit=10] (210.157, 45.375) -- (210.157, 25.875);

  \path[draw=black,line width=0.75pt,miter limit=10] (207.157, 25.875) -- (213.157, 25.875);

  \path[draw=black,line width=0.75pt,miter limit=10] (210.157, 76.988) -- (210.157, 60.375);

  \path[draw=black,line width=0.75pt,miter limit=10] (213.157, 76.988) -- (207.157, 76.988);

  \node[anchor=center] (drawio2tikzcenter11line0) at (209.25, 53.25){\fontsize{9.0pt}{10.8pt}\selectfont \(\ell_2(\tau)\)};

  \path[draw=black,line width=0.75pt,miter limit=4,fill=black] (106.875, 76.875) .. controls (106.875, 74.804) and (105.196, 73.125) .. (103.125, 73.125) .. controls (101.054, 73.125) and (99.375, 74.804) .. (99.375, 76.875) .. controls (99.375, 78.946) and (101.054, 80.625) .. (103.125, 80.625) .. controls (105.196, 80.625) and (106.875, 78.946) .. (106.875, 76.875) -- cycle;

  \path[draw=black,line width=0.75pt,miter limit=10] (90.698, 88.125) -- (102.375, 88.125);

  \path[draw=black,line width=0.75pt,miter limit=10] (102.375, 85.125) -- (102.375, 91.125);

  \path[draw=black,line width=0.75pt,miter limit=10] (58.125, 88.17) -- (69.698, 88.17);

  \path[draw=black,line width=0.75pt,miter limit=10] (58.125, 91.17) -- (58.125, 85.17);

  \node[anchor=center] (drawio2tikzcenter12line0) at (80.25, 88.5){\fontsize{9.0pt}{10.8pt}\selectfont \(\ell_3(\tau)\)};

  \path[draw=black,line width=0.75pt,miter limit=10] (103.875, 88.125) -- (132.975, 88.125);

  \path[draw=black,line width=0.75pt,miter limit=10] (103.875, 91.125) -- (103.875, 85.125);

  \node[anchor=center] (drawio2tikzcenter13line0) at (144, 88.5){\fontsize{9.0pt}{10.8pt}\selectfont \(\ell_1(\tau)\)};

  \path[draw=black,line width=0.75pt,miter limit=10] (155.625, 88.155) -- (181.875, 88.155);

  \path[draw=black,line width=0.75pt,miter limit=10] (181.875, 85.155) -- (181.875, 91.155);

  \path[draw=black,line width=0.75pt,miter limit=10] (63.278, 101.625) -- (102.375, 101.625);

  \path[draw=black,line width=0.75pt,miter limit=10] (102.375, 98.625) -- (102.375, 104.625);

  \path[draw=black,line width=0.75pt,miter limit=10] (17.843, 101.67) -- (51.255, 101.67);

  \path[draw=black,line width=0.75pt,miter limit=10] (17.843, 104.67) -- (17.843, 98.67);

  \path[draw=black,line width=0.75pt,miter limit=10] (103.875, 101.625) -- (119.25, 101.625);

  \path[draw=black,line width=0.75pt,miter limit=10] (103.875, 104.625) -- (103.875, 98.625);

  \path[draw=black,line width=0.75pt,miter limit=10] (128.565, 101.625) -- (147.375, 101.625);

  \path[draw=black,line width=0.75pt,miter limit=10] (147.375, 98.625) -- (147.375, 104.625);
\end{tikzpicture}
		}
		\caption{
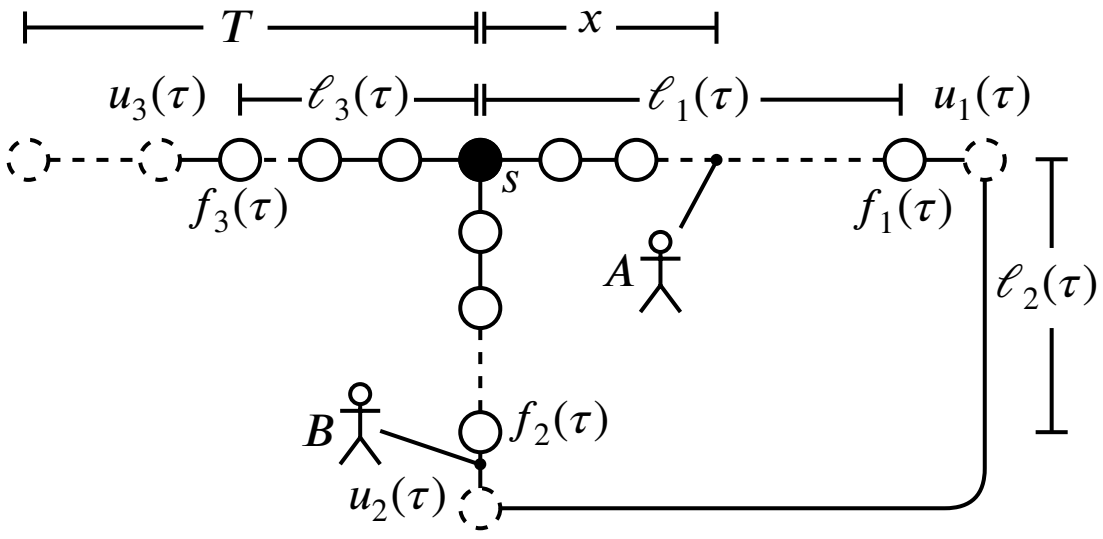
			The tadpole graph constructed at time \(\tau\).
			Searcher \(B\) is at the frontier of \(P_2(\tau)\); \(A\) is shown on \(P_1(\tau)\) at coordinate \(x\).
			The curved edge has unit weight, and the tail has length \(T\).
		}
		\label{fig:lower-bound-early}
	\end{paperfigure}

	We first bound \(\COSTOPTtwo\).
	If the graph is known in advance, one searcher can traverse the cycle while the other explores the tail.
	By \eqref{eq:early-tail-length}, the cycle has length at most \(2T + 2\), whereas visiting the end of the tail and returning to \(s\) takes \(2T\) time.
	Therefore,
	\[
		\COSTOPTtwo \le \max\set{2T + 2, 2T} = 2T + 2.
	\]

	We next show that \(\COSTALGtwo \ge 4T - 4\) by deriving separate lower bounds on \(\tau\) and on the time required after \(\tau\) to complete the exploration of \(G\).

	We use coordinates to describe the positions of the searchers at time \(\tau\).
	By the stopping condition, one searcher is at the frontier of \(P_2(\tau)\).
	Let \(B\) denote this searcher and \(A\) the other.
	Assign coordinates to the points on the three paths as follows: a point on \(P_1(\tau)\) has coordinate equal to its distance from \(s\) along \(P_1(\tau)\), every point on \(P_2(\tau)\) has coordinate zero, and a point on \(P_3(\tau)\) has coordinate equal to the negative of its distance from \(s\) along \(P_3(\tau)\).
	Let \(x\) be the coordinate of \(A\), as illustrated in Figure~\ref{fig:lower-bound-early}.
	Since \(u_1(\tau)\) and \(u_3(\tau)\) are unvisited, we have \(-\ell_3(\tau) - 1 < x < \ell_1(\tau) + 1\).
	Together with \(\ell_2(\tau) \ge \ell_3(\tau)\), this gives
	\begin{equation}
		-\ell_2(\tau) - 1 < x
		\quad\text{and}\quad
		x < \ell_1(\tau) + 1.
		\label{eq:early-coordinate-bounds}
	\end{equation}

	We bound the elapsed time \(\tau\) by considering which searcher has visited \(f_1(\tau)\).
	At least one of \(A\) and \(B\) has visited this vertex.
	If \(A\) has done so, its walk by time \(\tau\) has length at least \(\ell_1(\tau) + \lvert \ell_1(\tau) - x \rvert\), which is at least \(2\ell_1(\tau) - x\).
	If \(B\) has done so, its walk by time \(\tau\) has length at least \(2\ell_1(\tau) + \ell_2(\tau)\), which is greater than \(2\ell_1(\tau) - x - 1\) by \eqref{eq:early-coordinate-bounds}.
	Hence,
	\begin{equation}
		\tau \ge 2\ell_1(\tau) - x - 1.
		\label{eq:early-time}
	\end{equation}

	We then bound the time required to complete the exploration of \(G\).
	After time \(\tau\), some searcher must visit the end of the tail and return to \(s\).
	If \(B\) does so, it takes at least \(\ell_2(\tau) + 2T\) time.
	If \(A\) does so, it takes at least \(\min\set{x, \ell_2(\tau)} + 2T\) time: when it is on \(P_2(\tau)\) or \(P_3(\tau)\) at time \(\tau\), it takes at least \(x + 2T\) time; otherwise, it takes at least \(\min\set{x, \ell_1(\tau) + \ell_2(\tau) + 3 - x} + 2T\) time.
	Here, \(\ell_1(\tau) + \ell_2(\tau) + 3 - x > \ell_2(\tau)\) by \eqref{eq:early-coordinate-bounds}.
	Combining the bounds for \(A\) and \(B\), we obtain
	\begin{equation}
		\COSTALGtwo - \tau
		\ge \min\set{x, \ell_2(\tau)}
		+ 2T.
		\label{eq:early-remaining-time}
	\end{equation}

	Adding \eqref{eq:early-time} and \eqref{eq:early-remaining-time} gives the first inequality below.
	The second inequality follows from \eqref{eq:early-coordinate-bounds} and \(\ell_2(\tau) < \ell_1(\tau) + 1\).
	\begin{align*}
		\COSTALGtwo
		 & \ge 2\ell_1(\tau) - x - 1                          \\
		 & \qquad + \min\set{x, \ell_2(\tau)} + 2T            \\
		 & = \ell_1(\tau) + (\ell_1(\tau) + 1) - x - 2        \\
		 & \qquad + \min\set{x, \ell_2(\tau)} + 2T            \\
		 & > \ell_1(\tau) + \max\set{x, \ell_2(\tau)} - x - 2 \\
		 & \qquad + \min\set{x, \ell_2(\tau)} + 2T            \\
		 & = \ell_1(\tau) + \ell_2(\tau) - 2 + 2T             \\
		 & \ge 4T - 4,
	\end{align*}
	where the last inequality follows from \eqref{eq:early-tail-length}.

	Combining this lower bound with the upper bound on \(\COSTOPTtwo\) gives
	\begin{align*}
		\frac{\COSTALGtwo}{\COSTOPTtwo}
		 & \ge \frac{4T - 4}{2T + 2} \\
		 & = 2 - \frac{4}{T + 1}     \\
		 & \ge 2 - \frac{8}{L + 4}.
	\end{align*}

	\medskip
	\noindent\emph{Case 2.}\enspace
	Suppose that the stopping condition is not satisfied by time \(L^2\).
	At time \(L^2\), the adversary adds a unit-weight edge between \(u_1(L^2)\) and \(u_2(L^2)\), and extends \(P_3(L^2)\) so that the resulting tail has length \(L^2 / 2\).

	To verify that this extension is possible, we show that \(\ell_3(L^2) \le L^2 / 2 - 1\).
	Since \(\ell_3(L^2) \le \ell_2(L^2)\) and \(L / 2 \le L^2 / 2\), it suffices to prove that \(\ell_2(L^2) \le L / 2 - 1\).
	Suppose otherwise.
	Then \(\ell_2(t)\) reaches \(L / 2\) at some time \(t \le L^2\).
	At the first such time, a searcher has just visited a vertex at distance \(L / 2\) from \(s\), extending its path to length \(L / 2 + 1\).
	By the tie-breaking rule, a searcher is therefore at the frontier of \(P_2(t)\), and \(\ell_1(t) + \ell_2(t) \ge L\).
	Thus, the stopping condition is satisfied, contradicting the assumption of Case~2.
	Therefore,
	\begin{equation}
		\ell_2(L^2) \le \frac{L}{2} - 1.
		\label{eq:deadline-second-path}
	\end{equation}
	Let \(G\) denote the resulting tadpole graph.

	We first bound \(\COSTOPTtwo\).
	If the graph is known in advance, one searcher can traverse the cycle while the other explores the tail.
	Since \(\ell_1(L^2) \le L^2\), it follows from \eqref{eq:deadline-second-path} that the cycle has length at most \(L^2 + L / 2 + 2\), whereas visiting the end of the tail and returning to \(s\) takes \(L^2\) time.
	Therefore,
	\[
		\COSTOPTtwo \le \max\left\{L^2 + \frac{L}{2} + 2, L^2\right\} = L^2 + \frac{L}{2} + 2.
	\]

	We next show that \(\COSTALGtwo \ge 2L^2 - L / 2\).
	After time \(L^2\), some searcher must visit the end of the tail and return to \(s\).
	At time \(L^2\), each searcher is at least \(L^2 / 2 - \ell_3(L^2) - 1\) away from the end of the tail, since \(u_3(L^2)\) is unvisited.
	Returning from the end of the tail to \(s\) requires an additional \(L^2 / 2\) time.
	Hence, using \(\ell_3(L^2) \le \ell_2(L^2)\) and \eqref{eq:deadline-second-path},
	\begin{align*}
		\COSTALGtwo
		 & \ge L^2 + \bigl(L^2 / 2 - \ell_3(L^2) - 1\bigr) + L^2 / 2 \\
		 & \ge 2L^2 - \ell_2(L^2) - 1                                \\
		 & \ge 2L^2 - \frac{L}{2}.
	\end{align*}

	Combining these bounds gives
	\begin{align*}
		\frac{\COSTALGtwo}{\COSTOPTtwo}
		 & \ge \frac{2L^2 - L / 2}{L^2 + L / 2 + 2} \\
		 & = 2 - \frac{3L + 8}{2L^2 + L + 4}        \\
		 & > 2 - \frac{8}{L + 4}.
	\end{align*}
	The last inequality follows from \(8(2L^2 + L + 4) - (3L + 8)(L + 4) = L(13L - 12) > 0\).

	Since \(8 / (L + 4) < \delta\), either case gives a competitive ratio greater than \(2 - \delta\), proving the theorem.\qed
\end{proof}

Since unit-weight tadpole graphs are a subclass of unicyclic graphs with metric edge weights, this lower bound shows that our algorithm is optimal.

\section{Conclusion}

We established that the optimal competitive ratio for exploring unicyclic graphs with metric edge weights using two searchers is \(2\).
To the best of our knowledge, our lower bound of \(2\) is the largest known lower bound for the online graph exploration problem of general graphs with two searchers.

We conclude with two directions for future work.
First, it is natural to ask whether the metric assumption can be removed, even for tadpole graphs.
Our algorithm does not directly extend to non-metric edge weights, since it traverses every cycle edge, whereas an optimal exploration may not traverse a non-metric cycle edge.
Second, can a competitive ratio \(2\) be achieved for broader graph classes---for example, cactus graphs with metric edge weights?

% \appendix

% \input{sections/05-appendix.tex}

% \section*{Data availability}

% No data was used for the research described in the article.

\printcredits

\section*{Declaration of competing interest}

The authors declare that they have no known competing financial interests or personal relationships that could have appeared to influence the work reported in this article.

\section*{Declaration of generative AI and AI-assisted technologies in the manuscript preparation process}

During the preparation of this work, Daiki Okayama used OpenAI Codex with the GPT-6 Astra model to assist with manuscript formatting and language editing. After using this tool, the authors reviewed and edited the content as needed and take full responsibility for the content of the published article.

\section*{Acknowledgements}

The graph depicted in Figure~\ref{fig:unicyclic-structure} was inspired by the constellations Pegasus and Andromeda.
The lower bound in Section~\ref{sec:lower-bound} was inspired by the Magic Boat, a traditional Japanese origami.
This work was supported by JSPS KAKENHI Grant Number 23K28039.

\bibliographystyle{elsarticle-num-names}

\bibliography{references}



\end{document}